# An AI-for-AI system for multimodal biomedical research

Zongbo Han[1,2*], Wuyang Lan[1,2*], Tianrun Gao[1,2,3,4*], Siqi Zhang[1,2,3,4], Di Yin[1,2], Zifan Wang[1,2], Jing Chen[1,2], Wenzheng Wang[1,2], Jingxuan Ning[1,2], Huihuan Xu[1,2], Xiaoyu Wang[5], Xiaohong Liu[6,7], Ping Zhang[1], Jiangning Song[8], Changqing Zhang[9#], Guangyu Wang[1#]

[1]*State Key Laboratory of Networking and Switching Technology, Beijing University of Posts and Telecommunications, Beijing, China*

[2]*School of Information and Communication Engineering, Beijing University of Posts and Telecommunications, Beijing, China*

[3]*Institute of Medical Artificial Intelligence, South China Hospital of Shenzhen University, Shenzhen, Guangdong, China*

[4]*College of Computing and Data Science, Nanyang Technological University, Singapore*

[5]*Department of Experiment & Research, South China Hospital, Medical School, Shenzhen University, Shenzhen, China*

[6]*South China Hospital, Medical School, Shenzhen University, Shenzhen, Guangdong, China*

[7]*College of Electronics and Information Engineering, Shenzhen University, Shenzhen, Guangdong, China*

[8]*Biomedicine Discovery Institute and Department of Biochemistry and Molecular Biology, Monash University, Melbourne, Australia*

[9]*School of Artificial Intelligence, Tianjin University, Tianjin, China*

[*]These authors contributed equally to this work.

# Abstract

Artificial intelligence (AI) is increasingly central to biomedical research, enabling the integration of heterogeneous data to characterize biological and clinical tasks. However, developing effective multimodal AI models for open-ended biomedical research remains expertise-intensive, as varying tasks and modality combinations demand continual adaptation, limiting the scope of systematically explorable solutions.

Here we introduce Multimodal Scientist (MM-Scientist), a self-evolving AI-for-AI system that autonomously develops task-adapted multimodal AI models and learns from its own development experience. We establish an executable environment equipped with a standardized toolkit of reusable multimodal modelling components. Specifically, MM-Scientist couples two evolution loops: an inner evolution loop that leverages tree search and execution feedback to generate, evaluate and refine executable modelling programs, and an outer evolution loop that distils the resulting development trajectories into reusable experience to guide future AI development on new problems.

We evaluated MM-Scientist across more than 100 multimodal tasks spanning clinical-care pathways, cross-scale oncology modelling and clinical trial prediction. Across these benchmarking tasks, MM-Scientist outperformed general-purpose LLM methods and automated data-science agents. Notably, modelling experience accumulated from prior tasks improved performance on previously unseen clinical-trial prediction tasks in TrialBench, while the system also autonomously adapted to missing-modality conditions. Together, these findings highlight the broader potential of AI-for-AI to accelerate biomedical research, representing a paradigm shift from tools to solve isolated problems towards self-improving systems that learn from their own experiments to drive scientific discovery.

# Introduction

Artificial intelligence (AI) has become an essential tool for analyzing and modelling complex biological systems[1,2]. Rapid advances in biomedical data acquisition have generated increasingly diverse information sources, including clinical records, medical images, physiological signals, and molecular measurements[3]. Integrating these heterogeneous datasets enables a more comprehensive characterization of biological and clinical processes by capturing complementary information across different modalities. Consequently, multimodal AI has enabled major advances across biomedical research, from identifying therapeutic targets by combining single-cell transcriptomics with molecular interaction data[4-6], to predicting cancer prognosis from histological and molecular profiles [7-9], and immunotherapy response from pathology images and clinical reports[10,11].

However, developing multimodal AI for science remains a time-consuming and expertise-intensive endeavor, as multimodal AI development itself is an iterative experimental process. Researchers must determine how each modality is processed and represented, how cross-modal information is fused, and how the resulting model is trained to address specific task objectives[12,13]. As task objectives, data structures and modality combinations vary considerably across biomedical problems, these modelling decisions must be adapted accordingly. The multitude of possible choices across each stage creates a vast combinatorial design space, and navigating it to identify effective modelling architectures has traditionally required substantial domain expertise alongside repeated cycles of design, evaluation, and refinement.

Automated machine learning (AutoML) and large language model (LLM) agents provide foundational approaches for addressing this challenge. Multimodal AutoML frameworks, such as AutoMM[14] and AutoPrognosis-M[15], automate model selection and optimization within predefined design spaces. LLM agents further expand this flexibility by generating and refining executable programs, thereby enabling the development of scientific software with empirical research assistance (ERA) [16] and the automation of biomedical analysis workflows[17].

Despite these advances, extending automated AI development to open-ended biomedical research remains challenging. Biomedical measurements are frequently noisy, modalities are incomplete or missing, and distinct research tasks require tailored strategies for processing and integrating different data modalities[18]. Consequently, modelling strategies must be continually adapted, restricting the range of approaches that can be productively explored[19]. A central open question, therefore, is whether AI systems can learn autonomously from solving individual research problems, much as human scientists do, and transfer that accumulated experience to guide model development for new problems.

Here we introduce Multimodal Scientist (MM-Scientist), a self-evolving AI-for-AI system for multimodal biomedical research that autonomously develops task-adapted AI models and learns from its own development process. We established an executable development environment by integrating a standardized toolkit of reusable components, including data preprocessing methods, modality-specific representations, fusion modules, optimization objectives, and training procedures, to enable the construction and refinement of multimodal AI models across diverse biomedical tasks and modality combinations. Within each task, an inner evolution loop employs tree-structured search to generate and iteratively refine candidate modelling programs, using execution feedback to guide the exploration and selection of promising solutions. This iterative search also generates development trajectories that record modelling decisions, successive revisions of candidate programs, and observed execution outcomes. Across tasks, an outer evolution loop distils these trajectories into transferable modelling experience, which is subsequently retrieved to guide model development and optimization for new tasks. Together, these two establish a cumulative AI-for-AI paradigm in which experience accumulated from prior tasks informs model development for new problems.

To systematically evaluate MM-Scientist, we assessed its autonomous model-development capabilities across more than 100 multimodal tasks spanning clinical-care pathways, cross-scale oncology modelling, and cross-task clinical trial prediction. We first evaluated MM-Scientist along the clinical-care pathway using 17 MIMIC-derived datasets covering six clinical prediction tasks, ranging from emergency care to inpatient management. We then extended this evaluation to more complex, cross-scale oncology-related problems using The Cancer Genome Atlas (TCGA) cohorts, integrating tissue-level histological phenotypes, molecular profiles, and patient outcomes. Across these diverse benchmarks, MM-Scientist consistently outperformed general-purpose LLM prompting methods and automated data-science agents, demonstrating its ability to autonomously develop and optimize task-adapted multimodal models across diverse biomedical problems.

We further investigated whether modelling experience accumulated from prior tasks could guide AI development on previously unseen biomedical problems. When evaluated on TrialBench[20], an independent clinical-trial benchmark, we found that experience acquired from clinical and oncology tasks improved model development on unseen tasks involving distinct data modalities and prediction objectives. We also assessed MM-Scientist’s ability to autonomously adapt its model development and optimization under missing-modality conditions. Together, these findings illustrate how AI-for-AI systems can extend beyond isolated, task-specific optimization toward a cumulative, self-improving paradigm for biomedical discovery.

# Results

## Overview of MM-Scientist and the evaluation design

Developing multimodal AI models for biomedical research remains challenging due to the vast diversity of data modalities, prediction objectives, and modelling requirements across different tasks. Biomedical data, ranging from clinical records and medical images to physiological signals and molecular profiles, differ substantially in their structure, scale, and availability. Effective AI model development therefore demands coordinated decisions across data preprocessing, modality-specific representations, multimodal fusion, and model optimization, where numerous possible choices at each stage create an enormous combinatorial modelling space (**Fig. 1a**). Exploring this space typically requires substantial domain expertise alongside repeated cycles of model design, evaluation, and refinement. To automate this expertise-intensive workflow and enable modelling experience to accumulate across tasks, we developed MM-Scientist, a self-evolving AI-for-AI system that autonomously constructs task-adapted AI models for diverse biomedical research problems.

MM-Scientist integrates a standardized multimodal toolkit with inner and outer evolution loops, connecting autonomous model development with the accumulation and reuse of modelling experience (**Fig. 1b**). Within each task, the inner loop employs tree-structured program search to iteratively generate, evaluate, and refine candidate modelling programs using execution feedback. This enables the system to jointly explore and optimize modelling choices across all different stages, adapting multimodal AI models to task-specific data modalities and prediction objectives. Beyond individual tasks, the outer evolution loop distils completed development trajectories into structured, reusable modelling experience, capturing both effective strategies and insights from unsuccessful attempts. By retrieving relevant past experience to guide subsequent model development, MM-Scientist links task-specific experimentation with cross-task knowledge accumulation and reuse of modelling experience.

We first evaluated MM-Scientist across clinical-care pathways and cross-scale oncology benchmarks, spanning diverse prediction objectives, modality combinations, and biological scales, to assess its ability to autonomously develop task-adapted multimodal AI models (**Fig. 1c**). The clinical-care evaluation comprised 17 MIMIC-derived datasets covering six prediction tasks across emergency and inpatient care settings, involving heterogeneous combinations of structured electronic health records (EHRs), chest radiograph (CXR), electrocardiograms (ECGs), and free-text clinical notes. We further evaluated 78 cross-scale oncology modelling tasks across 11 TCGA cohorts that integrate high-resolution histopathology images, high-dimensional transcriptomic profiles, and clinical information. Spanning distinct biological scales and prediction objectives, ranging from tumour subtyping and molecular characterization to patient survival, these benchmarks required the system to adapt to markedly different data structures and modelling strategies.

We next investigated whether modelling experience accumulated from these tasks could transfer to previously unseen biomedical problems (**Fig. 1c**). Specifically, we evaluated MM-Scientist on TrialBench, which comprises 24 datasets across seven clinical-trial prediction tasks involving up to five heterogeneous modalities and diverse prediction objectives. This setting challenged the system to reuse prior modelling experience across distinct biomedical domains, data representations, and task requirements. To assess the relative contribution of outer loop, we compared MM-Scientist against both an expert-designed baseline model and an ablation variant without cross-task experience reuse. We also examined its ability to adapt multimodal models under naturally occurring missing-modality conditions within the TCGA cohorts. Together, these evaluations systematically examined whether MM-Scientist can autonomously adapt multimodal AI models to diverse biomedical tasks and leverage accumulated experience gained from prior tasks to guide subsequent model development.

## MM-Scientist autonomously develops AI models across clinical-care pathways

We assembled 17 MIMIC-derived datasets to evaluate MM-Scientist’s self-evolving capabilities in clinical-care pathway, from emergency department (ED) presentation to hospital discharge across six task categories: clinical phenotype, critical illness, hospitalization, length-of-stay, in-hospital mortality, and 72-hour ED revisit prediction. These tasks incorporate heterogeneous data modalities, including combinations of structured and longitudinal EHRs, CXRs, ECGs, and free-text clinical notes, each requiring tailored modelling strategies (**Fig. 2a**).

**Fig. 2b** shows the performance of MM-Scientist against comparative baselines across all benchmarks. As can be seen, MM-Scientist consistently outperformed all baseline methods across all the six task categories, ranking first in every category and achieving a significantly stronger overall average rank than the second-best method, namely MLEvolve ($P < 0.01$). Notably, this superior performance was maintained across all different input modalities, including EHR-only data as well as multimodal combinations pairing EHRs with CXRs, ECGs, or free-text clinical notes. **Fig. 2c** illustrates detailed evaluation on a multi-label clinical phenotype prediction task integrating multimodal CXR and EHR data across 25 diagnostic categories spanning multiple organs and tissues, including cardiovascular, metabolic, renal, respiratory, and infectious diseases. MM-Scientist outperformed MLEvolve across all 25 phenotypes, with largest performance gain observed for diabetes mellitus with complications, where the AUROC increased from 0.482 to 0.872. Together, these results demonstrate that MM-Scientist can autonomously construct task-adapted AI models that consistently outperform competing approaches across diverse clinical endpoint prediction tasks and heterogeneous data modalities.

### *Autonomous model refinement through within-task evolution*

To examine how MM-Scientist autonomously evolves multimodal models within individual tasks, we analysed its tree-structured evolution trajectory on the multi-label clinical phenotype prediction task **(Fig. 2d)**. Guided by iterative execution and performance feedback, MM-Scientist autonomously explored and refined modality-specific encoders, multimodal fusion strategies, and training objectives, achieving a substantial 34.8% relative improvement in terms of AUROC. These results demonstrate how MM-Scientist can autonomously explore, evaluate, and revise AI-generated models through iterative experimentation, enabling the system to actively guide the development and improvement of its own models.

## MM-Scientist autonomously develops models across biological scales in oncology

We next evaluated MM-Scientist on cross-scale oncology tasks spanning tissue morphology, molecular characteristics, and patient outcomes. Specifically, we conducted this evaluation across 11 TCGA cohorts comprising high-resolution whole-slide histopathology images, high-dimensional transcriptomic profiles, and clinical information. We organized these benchmarks into five task categories: histological subtype, molecular subtype, gene mutation, biomarker, and survival prediction (**Fig. 3a**). Collectively, these tasks required the system to adapt to different modality combinations integrating WSIs, transcriptomic profiles, and tabular clinical data.

At the tissue level, we evaluated histological subtype classification by distinguishing invasive ductal carcinoma (IDC) from invasive lobular carcinoma (ILC) in breast cancer (TCGA-BRCA; **Fig. 3b**). MM-Scientist achieved an AUROC of 0.952 outperforming the strongest baseline, MLEvolve. MM-Scientist also achieved the highest AUROC in distinguishing lung adenocarcinoma (LUAD) from lung squamous cell carcinoma (LUSC) across the TCGA-LUAD and TCGA-LUSC cohorts, as well as colon adenocarcinoma (COAD) from rectal adenocarcinoma (READ) in the TCGA-COADREAD cohort.

At the molecular level, we extended our evaluation from histological characterization to molecularly defined tumour subtypes (**Fig. 3c**). In gastric adenocarcinoma (TCGA-STAD cohort), MM-Scientist predicted epstein-barr virus positive (EBV), microsatellite instability-high (MSI), and chromosomal instability (CIN) subtypes from genomically stable (GS) gastric adenocarcinoma, achieving AUROCs ranging from 0.754 to 0.818. It also outperformed all evaluated baselines for molecular subtyping in breast cancer. We further examined fine-grained molecular characteristics through somatic mutation prediction using whole-slide histopathology images and transcriptomic profiles (**Fig. 3d**). MM-Scientist achieved the highest mean AUROC across the evaluated mutation targets in 11 cancer cohorts, supporting its capacity to develop AI models for diverse cancer types.

Furthermore, we extended molecular evaluation to clinically relevant biomarkers, including estrogen receptor (*ER*), progesterone receptor (*PR*), and human epidermal growth factor receptor 2 (*HER2*) status in invasive breast carcinoma, as well as microsatellite instability (*MSI*) status in colon and gastric adenocarcinomas (**Fig. 3e**). In breast cancer, MM-Scientist achieved an average AUROC of 0.812 across ER, HER2, and PR status prediction tasks, reaching an AUROC of 0.887 for ER status prediction and consistently outperforming MLEvolve across all three biomarkers. For MSI prediction, MM-Scientist achieved AUROCs of 0.845 in colon adenocarcinoma and 0.794 in gastric adenocarcinoma, respectively. Overall, MM-Scientist demonstrated superior performance across these clinically relevant biomarkers compared with existing baselines.

Finally, we extended our evaluation from tumour characterization to patient prognosis, assessing overall survival prediction across all 11 TCGA cancer cohorts. MM-Scientist achieved the highest concordance index (C-index) among all evaluated methods in every cohort, demonstrating consistent improvements over existing baselines across diverse malignancies (**Fig. 3f**). Beyond individual survival prediction, we further investigated whether MM-Scientist could stratify patients into clinically meaningful risk groups (**Fig. 3f**). Within each cohort, patients were stratified into high- and low-risk groups according to their predicted risk scores. Kaplan-Meier survival analyses revealed significant separation between the resulting survival curves across the evaluated cancer types, with high-risk patients consistently exhibiting poorer outcomes than low-risk patients ($P < 0.005$). Overall, these results demonstrate MM-Scientist’s ability to autonomously develop AI models across biological scales, spanning molecular characterization, gene mutation, histological subtyping, clinically relevant biomarker prediction, and patient survival prognosis.

## MM-Scientist evolves towards unseen clinical-trial scenarios

We next evaluated MM-Scientist’s evolution capabilities in a previously unseen application scenario. Specifically, we investigated whether modelling experience accumulated from prior tasks in MIMIC-based clinical care pathways and TCGA-based cross-scale oncology could facilitate model development for the unseen tasks. To test this, we evaluated MM-Scientist across 24 datasets from TrialBench, covering seven prediction tasks spanning three categories: clinical-trial planning, trial outcomes, and trial operational safety (**Fig. 4a**). TrialBench encompasses diverse multi-modal data, including molecular structures, free-text trial protocol descriptions, ICD-10 disease codes representing target indications, medical subject heading (MeSH) terms, and tabular data characterizing trial design and participant populations. All tasks were evaluated across their applicable clinical-trial phases (phases I-IV). We compared MM-Scientist against both an expert-designed baseline model implemented following TrialBench and an ablated variant of MM-Scientist that retained within-task evolution while excluding cross-task experience reuse.

For trial planning, we evaluated MM-Scientist on two distinct tasks: drug dose finding, which predicts dosage categories, and trial duration prediction, which estimates the time from trial initiation to completion (**Fig. 4b**). Across both benchmarks, MM-Scientist consistently benefited from outer evolution loop. For drug dose finding, incorporating accumulated modelling experience increased the AUROC from 0.773 to 0.800, outperforming the expert-designed baseline reproduced from TrialBench. Comparable gains were observed for trial duration prediction, where MM-Scientist achieved an $R^2$ of 0.504 in phase I, compared with 0.477 without the outer evolution loop and 0.423 for the manually implemented expert-designed baseline. Consistent improvements were also observed in phases II and III, demonstrating that accumulated modelling experience generalizes effectively across varied clinical-trial prediction objectives and input requirements.

We further examined the transfer of modelling experience to clinical-trial outcome prediction (**Fig. 4c**). Specifically, we considered two complementary tasks: trial approval prediction, which estimates whether a trial successfully passes a given phase, and trial failure reason identification, which distinguishes successful trials from failures associated with insufficient enrolment, safety concerns, or lack of efficacy. MM-Scientist outperformed both baselines across all four clinical phases for both tasks. For phase IV trial approval prediction, MM-Scientist achieved an AUROC of 0.854, compared with 0.834 without the outer evolution loop and 0.613 for the expert-designed baseline. Together, these results extend the observed benefits of cross-task experience reuse from trial planning to clinical- trial outcome prediction.

Finally, we evaluated trial conduct and safety prediction (**Fig. 4d**), including participant dropout, serious adverse events, and mortality events. MM-Scientist achieved performance in terms of AUROC across all four phases for each task. For phase II mortality event prediction, the outer evolution loop improved the AUROC from 0.851 to 0.880, compared with 0.813 for the expert-designed baseline. Consistent improvements were also observed for participant dropout and serious adverse event prediction across all clinical-trial phases. Together, these results demonstrate that modelling experience accumulated from prior biomedical tasks can improve autonomous model development for previously unseen clinical-trial problems, showing that MM-Scientist generalizes across tasks rather than optimizing models in isolation.

### ***Outer evolution improves AI modelling for unseen tasks***

To examine how MM-Scientist transfers accumulated modelling experience to new tasks, we analyzed one illustrative instance of its evolutionary search for mortality event prediction in phase I clinical trials (**Fig. 4e**). This task is particularly challenging due to the rarity of mortality events and heterogeneous, frequently incomplete trial records, presenting core modelling challenges shared with earlier MIMIC- and TCGA-based tasks. MM-Scientist retrieved and adapted relevant prior experiences, including class-imbalance handling strategies to emphasize underrepresented mortality events, missing-data imputation techniques to enhance model robustness, and ensemble learning strategies to improve predictive performance. Although the underlying biomedical tasks differ, these transferable strategies address fundamental bottlenecks in model training and optimization. With the outer evolution loop, the AUROC improved by 23.9% during evolutionary search, from 0.748 to a peak of 0.927. This case illustrates an AI-for-AI paradigm in which experience acquired from prior model development directly informs the autonomous development of new models for previously unseen biomedical tasks.

## **MM-Scientist achieves robust performance across modality-missing scenarios**

In real-world biomedical settings, data are frequently noisy, heterogeneous and incomplete, posing substantial challenges for autonomous multimodal modelling[21]. As illustrated in **Fig. 5a**, TCGA cohorts exhibit pronounced patterns of modality missingness across 11 cancer types, with varying subsets of molecular and clinical records available across patients. Such variability in modality availability complicates multimodal learning, as models must accommodate different combinations of input data. To investigate whether MM-Scientist can adapt to such heterogeneous and incomplete data conditions, we evaluated its performance under naturally occurring missing-modality patterns, spanning tumour subtype and biomarker prediction in TCGA-BRCA, as well as gene mutation and survival prediction in colorectal adenocarcinoma (TCGA-COADREAD) and kidney renal clear cell carcinoma (TCGA-KIRC). We first examined three TCGA-BRCA tasks spanning pathological characterization, from histological and molecular subtyping to biomarker prediction (**Fig. 5b**). These tasks exhibited distinct patterns of modality availability: histological subtype prediction predominantly comprised complete profiles alongside samples lacking whole-genome bisulfite sequencing (WGBS), whereas biomarker prediction encompassed more heterogeneous combinations, including the absence of WGBS alone or together with single-nucleotide polymorphism (SNP) data. Despite these variations, MM-Scientist consistently outperformed MLEvolve, achieving a particularly pronounced improvement in molecular subtype prediction (AUROC, 0.983 versus 0.804). Comparable advantages were also observed across both histological subtype and biomarker prediction.

We further extended our evaluation to gene mutation and survival prediction in TCGA-COADREAD and TCGA-KIRC (**Fig. 5c**). These tasks exhibited distinct patterns of modality availability: mutation prediction in TCGA-COADREAD predominantly relied on RNA sequencing and whole-slide images, whereas TCGA-KIRC retained a substantial proportion of complete multimodal profiles. For survival prediction, WGBS was frequently absent in TCGA-COADREAD, while TCGA-KIRC comprised both complete multimodal profiles and samples lacking WGBS. Across all ten mutation prediction tasks, MM-Scientist consistently outperformed MLEvolve, achieving higher mean AUROCs in KIRC (0.810 versus 0.727) and COADREAD (0.731 versus 0.647). Comparable improvements were also observed for survival prediction, with C-indices of 0.709 versus 0.676 in TCGA-KIRC and 0.627 versus 0.554 in TCGA-COADREAD, respectively. Across all these benchmarks, MM-Scientist consistently outperformed the evaluated baselines despite substantial variation in modality availability, highlighting its capacity for autonomous multimodal modelling under incomplete data conditions.

## Discussion

In the present study, we developed MM-Scientist, an AI-for-AI system that integrates iterative optimization of executable modelling programs with the accumulation and reuse of development experience across tasks. Across more than 100 multimodal biomedical benchmarks spanning clinical-care pathways, cross-scale oncology modelling, and clinical-trial prediction, MM-Scientist outperformed both general-purpose language-model approaches and automated data-science agents. Importantly, experience accumulated from prior biomedical tasks improved model development on previously unseen clinical-trial prediction problems. Together, these findings advance automated AI development beyond isolated, per-task model optimization towards a cumulative paradigm in which modelling decisions and their empirical outcomes serve as a source of transferable and reusable experience.

Developing multimodal biomedical models requires coordinated decisions across data preprocessing[22], modality-specific representation learning[23,24], cross-modal fusion[25,26] and model optimization[27,28]. As the effectiveness of these decision choices depends heavily on the prediction objective, data characteristics, and available modalities, no single static modelling strategy generalizes across all biomedical problems[29]. MM-Scientist addresses this challenge by formulating model development as a sequence of executable experiments, leveraging empirical performance feedback to systematically explore and refine alternative modelling solutions. Through within-task evolution, its tree-structured search evaluates diverse candidate modelling pipelines while iteratively refining promising solutions based on execution feedback. The system’s performance across clinical-care pathways and oncology benchmarks, coupled with its resilience to incomplete modality availability, demonstrates the broad applicability of this paradigm across heterogeneous clinical and biological settings. Unlike approaches that rely on predefined model configurations, executable program search enables multiple stages of a modelling pipeline to be co-adapted jointly in response to task-specific evidence.

The evolution trajectory for MUC16 mutation prediction in lung adenocarcinoma (TCGA-LUAD) provides a representative example of this process. The evolution trajectory revealed multiple branching paths, reflecting the exploration of diverse candidate models and the selection of promising designs for further optimization. Successive improvements were implemented across the selected model configurations along the optimization trajectory, highlighting MM-Scientist’s capacity to navigate complex, diverse model design spaces and identify effective solutions for fine-grained molecular prediction tasks.

A second key advance is the system’s ability to learn from AI model development itself. Although automated machine learning frameworks and language-model agents can optimize models through iterative search, the experience acquired during this optimization process is rarely retained systematically or transferred across problems. MM-Scientist bridges task-specific optimization and cross-task learning by distilling development trajectories into reusable modelling experience. Our clinical-trial evaluations showed that this accumulated experience enhances model development in previously unseen biomedical domains, despite substantial differences in prediction objectives and input modalities. Analysis of the evolutionary search further illustrated how strategies encountered in prior clinical and oncology tasks, including class-imbalance handling, missing-data processing, and ensemble learning, directly informed subsequent modelling decisions. These observations suggest that transferable modelling knowledge need not be restricted to a single biological domain, but can instead arise from shared computational bottlenecks across otherwise distinct biomedical problems. By enabling the outcomes of earlier experiments to guide subsequent searches, MM-Scientist establishes a mechanism through which autonomous AI development becomes cumulative rather than repeatedly starting every individual task.

To further investigate the mechanisms underlying our optimization strategy, we conducted ablation experiments by dissecting two core components of the iterative optimization process. Specifically, we compared two ablated variants against the full within-task search: (1) MM-Scientist without iterative refinement (parallel-only), which replaces tree-based search with independent parallel generation of candidate models, eliminating feedback-guided refinement across successive search iterations; and (2) MM-Scientist without parallel exploration (serial-only), which restricts tree-based search to a single sequential trajectory, iteratively refining one candidate based on experimental feedback without branching into alternative modelling directions. Computational resources allocated to each search node were held constant across all settings. We conducted experiments across all phases of four distinct tasks within TrialBench: drug dose finding, patient dropout prediction, trial approval prediction, and trial duration prediction. For instance, in drug dose finding, MM-Scientist achieved an AUROC of 0.773, outperforming both the parallel (0.690) and serial (0.671) variants by an absolute margin exceeding 7.3%. These findings underscore the complementary roles of parallel exploration and feedback-guided iterative refinement in autonomous AI development.

Several challenges and limitations remain to be addressed. First, our evaluations were conducted on retrospective benchmarks with predefined prediction objectives and evaluation metrics, leaving open how MM-Scientist performs in more open-ended scientific discovery settings where hypotheses and problem formulations evolve dynamically. Second, although accumulated modelling experience improved performance on previously unseen tasks, its scalability and transferability across broader scientific domains and longer sequences of tasks remain to be systematically investigated. Advancing this capability will require principled mechanisms to continually curate, evaluate, refine accumulated experience, and autonomously improve the model-development process itself, while ensuring the reliability and reproducibility of autonomously generated models.

Looking ahead, MM-Scientist represents a broader AI-for-AI paradigm in which AI systems not only develop models for scientific problems, but also learn from their own empirical development trajectories and experience to improve subsequent model development. Beyond accelerating routine pipeline and model development, this paradigm could empower researchers to systematically explore and test a wider spectrum of biological hypotheses, investigate unexpected findings, and prioritize promising high-value candidates for experimental validation. By transforming computational modelling into a cumulative and self-improving process, this AI-for-AI paradigm has the potential to accelerate biomedical research and discovery.

# Methods

## MM-Scientist framework

MM-Scientist is a self-evolving AI-for-AI system that autonomously develops and optimizes multimodal AI models for diverse multimodal biomedical research problems. Specifically, it integrates a standardized multimodal toolkit with an inner evolution loop and an outer evolution loop to enable autonomous AI model development. The standardized toolkit provides reusable components for data preprocessing, modality-specific encoding, multimodal fusion, optimization objectives and training, which can be flexibly assembled into executable modelling programs. The inner evolution loop employs execution-guided, tree-based search to iteratively generate, evaluate and refine candidate programs in a sandbox environment, recording modelling decisions, modifications and experimental outcomes as development trajectories. The outer evolution loop distils these trajectories into structured, reusable modelling experience, which is retrieved to guide model development on subsequent tasks. Together, these components connect task-specific model optimization with cross-task experience accumulation and reuse.

**Standardized multimodal toolkit**. To support autonomous exploration of this space, MM-Scientist employs a standardized multimodal toolkit built upon the principles of MultiBench[30] and MultiBench++[31]. This toolkit abstracts biomedical multimodal modelling operations into a unified set of modular, programmable components, organized into five categories: data preprocessing, modality-specific representations, fusion modules, optimization objectives and training procedures [30,31,32]. These components share standardized input-output interfaces, allowing MM-Scientist to flexibly assemble them into executable modelling programs and modify, replace or extend individual modules during iterative search.

To address the heterogeneity of biomedical data, the toolkit provides three modules which are Data preprocessing, Encoder and Multimodal fusion modules for data harmonization and modality-specific representations. The Data preprocessing module incorporates ten distinct tools, including fundamental techniques like min-max scaling and median imputation. Furthermore, it introduces advanced parallel image pipelines and a GPU-accelerated operator specifically designed for large-scale image loading. The Encoder module provides fourteen modality-specific encoders, including multi-layer perceptrons[33] and LSTMs[34,35] for tabular and sequential data, 2D[36,37] and 3D[38,39] convolutional encoders for image and volumetric data, and Transformers[40] and Vision Transformers[41]. Furthermore, it incorporates specialized pre-trained encoders tailored for text, image, tabular, and audio modalities[42,43]. For multimodal integration, the toolkit equips agent with a comprehensive library of twenty-three distinct fusion operators, ranging from early feature concatenation[44] and decision-level ensembling[45] to more advanced mechanisms such as gated fusion[46,47] and cross-modal attention. These components empower MM-Scientist to process a wide spectrum of modalities spanning multiple biological and clinical scales.

Beyond the processing and fusion of diverse modalities, the toolkit provides robust optimization procedures tailored to real-world clinical challenges. In Optimization and Training procedures module totally comprises twenty-five distinct tools. These include specialized loss functions tailored to diverse task objectives, such as imbalance-aware losses for classification and the Cox negative partial log-likelihood for survival analysis, as well as robust training strategies like learning rate scheduling and gradient norm clipping. Especially, since missing modalities are prevalent in practice, the toolkit natively supports advanced mechanisms like modality dropout[48], the More-vs-Fewer auxiliary loss, and Dynamic Mixture of Modality Experts[49]. By integrating these specialized biomedical components and optimization strategies, the toolkit provides a comprehensive and robust foundation for constructing adaptable multimodal machine learning models. To ensure reliable and reproducible evaluation, MM-Scientist employs a controlled execution sandbox to evaluate candidate multimodal modelling programs and collect structured feedback for subsequent model optimization. Before execution, an LLM-based code reviewer examines each candidate program for potential data leakage and critical logic errors, generating a revised version when such issues are identified.

**Inner Evolution Loop.** To iteratively develop and optimize multimodal AI models for individual biomedical tasks, MM-Scientist employs an inner evolution loop organized around a tree-structured program search. The evolution tree records the relationships between candidate programs and their evaluation scores, enabling successive program modifications to be tracked throughout the search. As illustrated in **Fig. 1b**, each iteration involves four stages: generating candidate programs, evaluating their performance in an execution sandbox, selecting promising program nodes based on their evaluation scores, and proposing targeted mutations to guide the next iteration. Through this cyclic process, MM-Scientist systematically explores the combinatorial search space to develop task-adapted multimodal AI models.

**Outer evolution loop.** To accumulate and reuse structured experience across tasks, MM-Scientist introduces a cross-task outer evolution loop mechanism. As tasks over time $(T_1, T_2, \ldots, T_t)$ are sequentially addressed, the system distils completed development trajectories into a persistent, global knowledge base.

## Datasets for evaluation design

In this study, we comprehensively evaluate MM-Scientist on multiple biomedical evaluation domains, including clinical-care prediction, cross-scale oncology modelling, cross-task transfer on TrialBench, and missing-modality robustness.

**Clinical-care prediction.** To evaluate the performance of MM-Scientist in clinical care scenarios, we curated 17 task-specific datasets derived from the MIMIC database, including MIMIC-IV[52], MIMIC-IV-ED[53], MIMIC-CXR[54], MIMIC-IV-Note[55]. It integrates four heterogeneous data modalities: structured EHRs, ECG, CXR, and unstructured clinical notes. Furthermore, the CPB is designed to cover the complete emergency patient care pathway, encompassing six clinical prediction tasks: clinical phenotype classification (CPC), critical illness prediction (CIP), hospitalization prediction (HP), length-of-stay prediction (LoSP), in-hospital mortality prediction (IHMP), and emergency department revisit prediction (EDRP). Dataset construction followed established protocols from prior studies where applicable. For established datasets, we retained the predefined training, validation, and test partitions, whereas datasets constructed in this study were split at the patient level to prevent information leakage. Below we present the detailed evaluation settings for these tasks.

*Clinical phenotype classification*. We evaluated the performance of MM-Scientist in clinical phenotype classification, which aimed to perform multi-label prediction for 25 clinical phenotypes. Specifically, this task was evaluated on three distinct datasets with different multimodal combinations, including CPC-1 and CPC-2 utilizing paired structured EHRs and CXRs, and CPC-3 utilizing paired structured EHRs and unstructured clinical notes.

*Critical illness prediction*. We further evaluated the system on critical illness prediction, which aimed to identify whether emergency department patients were in a critical condition. Specifically, this task was similarly evaluated as a binary classification utilizing structured EHR data.

*Hospitalization prediction*. We evaluated the performance of MM-Scientist in hospitalization prediction, which aimed to determine whether emergency department patients required inpatient admission. Specifically, this task was formulated as a binary classification utilizing solely structured EHR data.

*Length-of-stay prediction*. To evaluate the model's ability to anticipate healthcare resource utilization, we performed length-of-stay prediction, which aimed to predict whether a patient's hospitalization would exceed specific duration thresholds. Specifically, this task was evaluated on four datasets utilizing paired EHRs and CXR, including predicting a 7-day threshold for patients with atrial fibrillation (LoSP-1) and sepsis-related heart disease (LoSP-2), as well as a 3-day threshold for the same respective cohorts (LoSP-3, LoSP-4).

*In-hospital mortality prediction*. We then evaluated the system on in-hospital mortality prediction, which aimed to predict the survival outcomes of admitted patients. Specifically, this task was comprehensively evaluated on seven distinct datasets across various patient cohorts and multimodal combinations. These included patients with atrial fibrillation utilizing paired EHRs and CXRs (IHMP-1) or electrocardiograms (ECG) (IHMP-2), patients with coronary artery diseases utilizing EHRs paired with ECG (IHMP-3) or CXR (IHMP-4), as well as general and ICU patients utilizing EHRs combined with CXRs (IHMP-5, IHMP-6) or clinical notes (IHMP-7).

*Emergency department revisit prediction*. Finally, we evaluated the performance of MM-Scientist in emergency department revisit prediction, which aimed to assess the risk of patients returning to the emergency department within 72 hours. Specifically, this prediction task was evaluated utilizing structured EHR data.

**Cross-scale oncology modelling.** To evaluate the capabilities of the model in cross-scale oncology tasks and complex multimodal fusion, we constructed a large-scale Multimodal Oncology Benchmark based on The Cancer Genome Atlas (TCGA)[56,57]. This benchmark integrates three heterogeneous data modalities: WSIs, transcriptomic expression profiles (mRNA), and tabular clinical data. Overall, it encompasses 78 specific tasks across 11 independent cancer cohorts, systematically spanning predictive objectives from the histopathological to the molecular and genomic levels. These cohorts include TCGA-BLCA (bladder urothelial carcinoma), TCGA-BRCA (breast invasive carcinoma), TCGA-COADREAD (colorectal adenocarcinoma), TCGA-HNSC (head and neck squamous cell carcinoma), TCGA-KIRC (kidney renal clear cell carcinoma), TCGA-LIHC (hepatocellular carcinoma), TCGA-LUAD (lung adenocarcinoma), TCGA-LUSC (lung squamous cell carcinoma), TCGA-PAAD (pancreatic adenocarcinoma), TCGA-SKCM (skin cutaneous melanoma), and TCGA-STAD (gastric adenocarcinoma). Furthermore, all specific tasks spanned five major categories: (1) histological subtype prediction. (2) molecular subtype classification. (3) biomarker prediction. (4) gene mutation prediction. (5) survival prediction. Below we present the detailed evaluation settings for these tasks.

*Histological subtype prediction tasks.* Histological subtyping serves as the foundational diagnostic step in oncology, providing critical morphological context for disease classification. The category aimed to differentiate distinct histological classifications by WSIs and tabular clinical data. Specifically, MM-Scientist was evaluated on the TCGA-COADREAD cohort for differentiating colon adenocarcinoma from rectal adenocarcinoma, the combined TCGA-LUAD and TCGA-LUSC cohorts for distinguishing lung adenocarcinoma from lung squamous cell carcinoma, as well as the TCGA-BRCA cohort for classifying invasive ductal carcinoma (IDC) versus invasive lobular carcinoma (ILC). All three evaluations were formulated as binary classification tasks to assess the system's ability to capture heterogeneous morphological patterns across different tissues.

*Molecular subtype classification.* Following histological subtyping, we evaluated MM-Scientist on molecular subtype classification tasks, which aimed to identify specific molecular signatures and tumours microenvironment characteristics using paired WSIs and clinical data. Specifically, MM-Scientist was evaluated on the TCGA-BRCA cohort for four-class molecular subtyping (TNBC, HER2, Luminal A, and Luminal B). Additionally, it was evaluated on the TCGA-STAD cohort[58] for predicting microsatellite instability (MSI versus GS/CIN), Epstein-Barr virus infection status (EBV versus Non-EBV), and genomic stability (GS vs. CIN).

*Biomarker prediction.* The precise identification of clinical biomarkers is essential for stratifying patients and guiding personalized targeted therapies. To evaluate the MM-Scientist’s capacity to predict these critical targets, we utilized paired WSIs and clinical data. Specifically, MM-Scientist was evaluated on the TCGA-BRCA cohort for predicting hormone receptor status, including Estrogen Receptor (ER), Progesterone Receptor (PR), and Human Epidermal Growth Factor Receptor 2 (HER2) positivity. Furthermore, it was evaluated on the TCGA-COAD and TCGA-STAD cohorts for predicting cohort-specific diagnostic biomarkers.

*Gene mutation prediction.* To assess the system's ability to capture deep genomic alterations, we formulated gene mutation prediction as 55 independent binary classification subtasks. By integrating WSIs with high-dimensional transcriptomic expression profiles, MM-Scientist was evaluated across all 11 independent TCGA cancer cohorts. For each cohort, the system was tasked with predicting the somatic mutation status of its five most frequently mutated genes in each cohort (e.g., *TP53*, *TTN*, *MUC16*, and *KDM6A* in the TCGA-BLCA cohort).

*Survival prediction.* The survival prediction tasks aimed to predict patient outcomes through time-to-event survival analysis. Utilizing the multimodal combination of WSIs and mRNA data, MM-Scientist was evaluated on overall survival prediction across the 11 TCGA cohorts. These tasks rigorously tested the model's ability to fuse multimodal signals for longitudinal risk assessment.

**Cross-task transfer on TrialBench.** To evaluate whether the modelling experience accumulated by MM-Scientist can be successfully transferred to unseen domains, we utilized TrialBench[20], an independent clinical-trial benchmark. Unlike the clinical care and oncology scenarios, this benchmark introduces a new scenario with previously unseen biomedical problems, thereby rigorously assessing the system's capacity for cross-task experience reuse. Specifically, this benchmark integrates up to five highly heterogeneous modalities: drug molecular structures (SMILES), disease codes (ICD-10), unstructured trial text, categorical/numerical tabular features, and Medical Subject Headings (MeSH). Overall, it encompasses 24 specific datasets spanning seven major clinical trial prediction tasks across different trial phases (Phase I-IV). To ensure experimental fairness, all datasets retained their predefined training and test partitions. Based on their clinical objectives, these seven tasks are systematically categorized into three primary domains: trial planning, trial outcomes, and trial operational safety. Below we present the detailed evaluation settings for these categories.

*Trial planning tasks.* This category focuses on predicting the foundational design and execution timeline of clinical trials, which encompasses two tasks: drug dose finding and trial duration prediction. In the drug dose finding task, MM-Scientist aims to construct models to predict drug dosage categories. Specifically, this task was evaluated as a comprehensive dataset encompassing all clinical phases, utilizing a dual-modality combination of drug molecular structures (SMILES) and MeSH terms. In the trial duration prediction task, MM-Scientist aims to construct models to estimate the time from trial initiation to completion, a task evaluated independently across three datasets corresponding to Phase I, II, III trials utilizing the complete integration of all five modalities.

*Trial outcomes tasks.* These tasks focus on predicting clinical-trial outcomes, encompassing two tasks, including trial approval prediction and trial failure reason identification. For both tasks, MM-Scientist aims to construct predictive models evaluated independently across four phase-specific datasets (Phase I-IV) utilizing the complete integration of all five modalities.

*Trial operational safety tasks.* This category focuses on monitoring patient retention and assessing critical safety events during trial execution, which encompasses three tasks: participant dropout prediction, serious adverse events prediction[59], and mortality event prediction. To comprehensively assess these safety-critical endpoints, MM-Scientist aims to construct specialized models for each task, all of which were evaluated across Phase I to Phase IV trials using the full five-modality combination.

**Missing-modality robustness evaluation**. Building upon the Multimodal Oncology Benchmark, we systematically expanded the data space across the 11 TCGA cohorts by integrating four additional omics modalities: copy number alterations (CNA), microRNA (miRNA) expression, single nucleotide polymorphisms (SNP), and whole-genome bisulfite sequencing (WGBS). Based on a comprehensive analysis of data missingness, we selected three specific cohorts, namely TCGA-BRCA, TCGA-KIRC, and TCGA-COADREAD, which are characterized by highly complex missing patterns and substantial average missing rates of 6.91%, 11.14%, and 45.07%, respectively. To strictly prevent information leakage, the dataset construction and multimodal pairing protocols were established following prior literature. We retained the naturally occurring missing-modality patterns without introducing additional artificial masking.

## Comparative methods

We evaluated our approach against three general LLM-based baselines, including Vanilla [60], Chain-of-Thought (CoT)[61] and ReAct[62], as well as three data-science agents, DSWizardAgent[63], AIDE[64] and MLEvolve[65]. Vanilla uses a single LLM call to generate executable code directly from the task description. The generated code was executed without subsequent revision, and a separate LLM call summarized the execution output. In contrast, our CoT implementation generates and scores candidate approaches before implementing the highest-scoring one and executing the resulting code without revision. ReAct adopts an iterative reasoning–action framework, in which the LLM alternates between generating actions and incorporating execution observations until the task is completed. We also evaluated our approach against specialized agents developed for automated data science and machine learning. DSWizardAgent uses a plan-first workflow for biomedical data analysis, in which analysis plans are generated and refined before code implementation. AIDE formulates machine-learning development as iterative exploration and refinement in the space of code. MLEvolve employs a self-evolving framework for automated machine-learning algorithm discovery. For a fair comparison, all baseline methods were implemented using GPT-5.1[66] as the underlying language model, consistent with MM-Scientist.

## Figure legends

**Figure 1 | Overview of MM-Scientist and evaluation design.**

**a,** Multimodal biomedical modelling landscape, encompassing a vast combinatorial design space, including data preprocessing, modality-specific encoding, multimodal fusion, optimization objectives, and training procedures. **b,** Overall framework of MM-Scientist. Driven by an autonomous multimodal agent and supported by a standardized toolkit, the system executes two complementary evolution loops: the inner evolution loop iteratively generates, evaluates and refines candidate programs using execution feedback and program search trees, whereas the outer evolution loop distils development trajectories into reusable modelling experience that guides AI development across tasks. **c,** Comprehensive evaluation across biomedical tasks. MM-Scientist is evaluated and benchmarked on clinical-care pathway prediction tasks from MIMIC-derived datasets, cross-scale oncology tasks from TCGA, and previously unseen clinical-trial prediction tasks from TrialBench, assessing both autonomous within-task AI model development and cross-task experience transfer.

**Figure 2 | Performance of MM-Scientist across the clinical-care pathway.**

**a,** Overview of the clinical-care pathway benchmarks, encompassing 17 MIMIC-derived benchmark tasks spanning the entire emergency care pathway across six clinical stages and four data modalities: structured EHRs, ECGs, chest X-ray images, and clinical notes. **b,** Performance evaluation across clinical prediction tasks, displaying overall average rankings, category-level average rankings, and rankings for individual benchmarks. **c,** Fine-grained performance on multimodal multi-label classification of 25 clinical phenotypes, comparing AUROCs between MM-Scientist and the second-best method, MLEvolve. **d,** Evolution trajectory analysis. Tree-based evolution trajectories illustrate successive modelling refinements guided by execution feedback, with annotated nodes highlighting key modelling and training modifications introduced throughout the evolution process. Relative gains are calculated with respect to the initial model at the root node.

**Figure 3 | MM-Scientist enables multimodal AI development for cross-scale oncology tasks.**

**a,** Overview of the cross-scale multimodal oncology benchmark derived from the TCGA cohorts, encompassing five prediction tasks categories across three data modalities: WSIs, transcriptomic profiles, and tabular clinical records. **b,** Histological subtype prediction. Performance comparison for invasive breast carcinoma (TCGA-BRCA), distinguishing invasive ductal carcinoma (IDC) from invasive lobular carcinoma (ILC) using combined WSI and clinical data. c, Molecular subtype prediction. Classification of gastric adenocarcinoma (TCGA-STAD) based on a hierarchical decision tree (left), alongside AUROC comparisons across three subtype classification tasks (right). **d,** Gene mutation prediction. AUROC performance for identifying specific target gene mutations across 11 distinct cancer cohorts. **e,** Biomarker prediction. AUROC evaluation for biomarker identification across three cancer cohorts (TCGA-STAD, TCGA-COAD, and TCGA-BRCA), encompassing MSI status, hormone receptors, and HER2 status. **f,** Overall survival prediction across 11 cancer cohorts. Radar plots summarize the C-indices across cancer cohorts (left), and Kaplan–Meier curves illustrate survival stratification between high- and low-risk patient groups in representative cancer types (right). Error bars denote the standard deviation across five-fold cross-validation.

**Figure 4 | Outer evolution loop of MM-Scientist for previously unseen clinical-trial tasks.**

**a,** Overview of the outer evolution loop for agentic multimodal modelling. Development trajectories from prior clinical-care and biomedical tasks are distilled into reusable experience to guide AI model development on previously unseen clinical-trial benchmarks. These downstream tasks integrate up to five multimodal inputs, including molecular data, protocol text, ICD-10 codes, MeSH terms, and tabular trial records across three task categories: trial planning, trial outcomes, and operational safety. **b,** Trial planning tasks, encompassing drug dose finding and trial duration prediction across clinical phases, evaluated using AUROC and $R^2$, respectively. **c,** Trial outcome prediction tasks, showing AUROC comparisons for failure reason identification and trial approval prediction across phases I-IV**. d,** Trial operational safety tasks, showing AUROC comparisons for participant dropout, serious adverse events, and mortality event prediction across phases I-IV. Values displayed on the bars indicate AUROC or $R^2$ scores, as appropriate for each task. Bar plots compare three configurations: expert-designed baselines (pink), MM-Scientist without the outer evolution loop (blue), and MM-Scientist with the outer evolution loop (purple**). e,** Representative strategies from cross-task experience transfer for phase I mortality event prediction. Performance trajectories for mortality event prediction with outer evolution loop (left), while the evolution tree illustrates how modelling strategies distilled from prior tasks guide successive AI model refinements (right).

**Figure 5 | Robustness of multimodal modelling under modality missingness.**

**a,** Variation in modality availability across 11 TCGA cancer cohorts, illustrating heterogenous patterns of the observed and missing data modalities across patients. **b,** Predictive performance across three invasive breast carcinoma (TCGA-BRCA) prediction tasks under naturally occurring modality missingness settings, encompassing histological subtype, molecular subtype, and biomarker prediction. **c,** Performance across renal and colorectal cancer prediction tasks, comparing MM-Scientist and MLEvolve on gene mutation and overall survival prediction tasks in kidney renal clear cell carcinoma (TCGA-KIRC) and colorectal adenocarcinoma (TCGA-COADREAD), evaluated using AUROC and C-index, respectively. **In b and c,** left panels depict the distributions of available modality combinations and corresponding sample counts, whereas right panels compare predictive performance.

# Figure 1

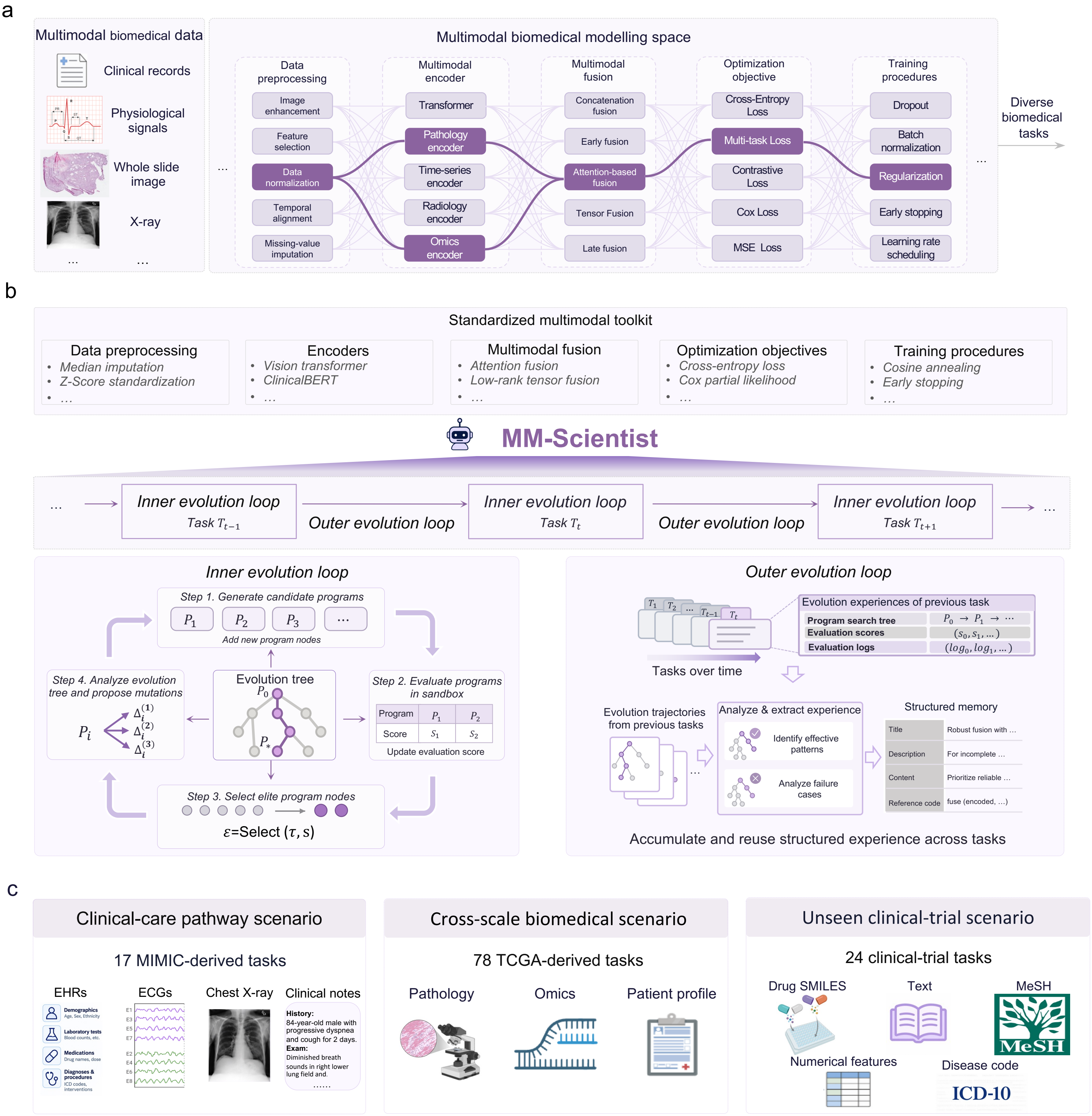

a
Multimodal biomedical data
Clinical records
Physiological signals
Whole slide image
X-ray
…
…
Multimodal biomedical modelling space
…
Data preprocessing
Image enhancement
Feature selection
Data normalization
Temporal alignment
Missing-value imputation
Multimodal encoder
Transformer
Pathology encoder
Time-series encoder
Radiology encoder
Omics encoder
Multimodal fusion
Concatenation fusion
Early fusion
Attention-based fusion
Tensor Fusion
Late fusion
Optimization objective
Cross-Entropy Loss
Multi-task Loss
Contrastive Loss
Cox Loss
MSE Loss
Training procedures
Dropout
Batch normalization
Regularization
Early stopping
Learning rate scheduling
…
Diverse biomedical tasks
b
Standardized multimodal toolkit
Data preprocessing
• Median imputation
• Z-Score standardization
• …
Encoders
• Vision transformer
• ClinicalBERT
• …
Multimodal fusion
• Attention fusion
• Low-rank tensor fusion
• …
Optimization objectives
• Cross-entropy loss
• Cox partial likelihood
• …
Training procedures
• Cosine annealing
• Early stopping
• …
MM-Scientist
…
Inner evolution loop
Task $T_{t-1}$
Outer evolution loop
Inner evolution loop
Task $T_t$
Outer evolution loop
Inner evolution loop
Task $T_{t+1}$
…
Inner evolution loop
Step 1. Generate candidate programs
$P_1$
$P_2$
$P_3$
…
Add new program nodes
Step 2. Evaluate programs in sandbox
Program $P_1$ $P_2$
Score $S_1$ $S_2$
Update evaluation score
Step 3. Select elite program nodes
$\varepsilon$=Select $(\tau, s)$
Step 4. Analyze evolution tree and propose mutations
$P_i$
$\Delta_i^{(1)}$
$\Delta_i^{(2)}$
$\Delta_i^{(3)}$
Evolution tree
$P_0$
$P_*$
Outer evolution loop
$T_1$
$T_2$
…
$T_{t-1}$
$T_t$
Tasks over time
Evolution experiences of previous task
Program search tree $P_0 \rightarrow P_1 \rightarrow \cdots$
Evaluation scores $(s_0, s_1, \ldots)$
Evaluation logs $(log_0, log_1, \ldots)$
Evolution trajectories from previous tasks
…
Analyze & extract experience
Identify effective patterns
Analyze failure cases
Structured memory
Title Robust fusion with …
Description For incomplete …
Content Prioritize reliable …
Reference code fuse (encoded, …)
Accumulate and reuse structured experience across tasks
c
Clinical-care pathway scenario
17 MIMIC-derived tasks
EHRs
Demographics
Age, Sex, Ethnicity
Laboratory tests
Blood counts, etc.
Medications
Drug names, dose
Diagnoses & procedures
ICD codes, interventions
ECGs
E1
E3
E5
E7
E2
E4
E6
E8
Chest X-ray
Clinical notes
History:
84-year-old male with progressive dyspnea and cough for 2 days.
Exam:
Diminished breath sounds in right lower lung field and.
……
Cross-scale biomedical scenario
78 TCGA-derived tasks
Pathology
Omics
Patient profile
Unseen clinical-trial scenario
24 clinical-trial tasks
Drug SMILES
Text
MeSH
MeSH
Numerical features
Disease code
ICD-10

# Figure 2

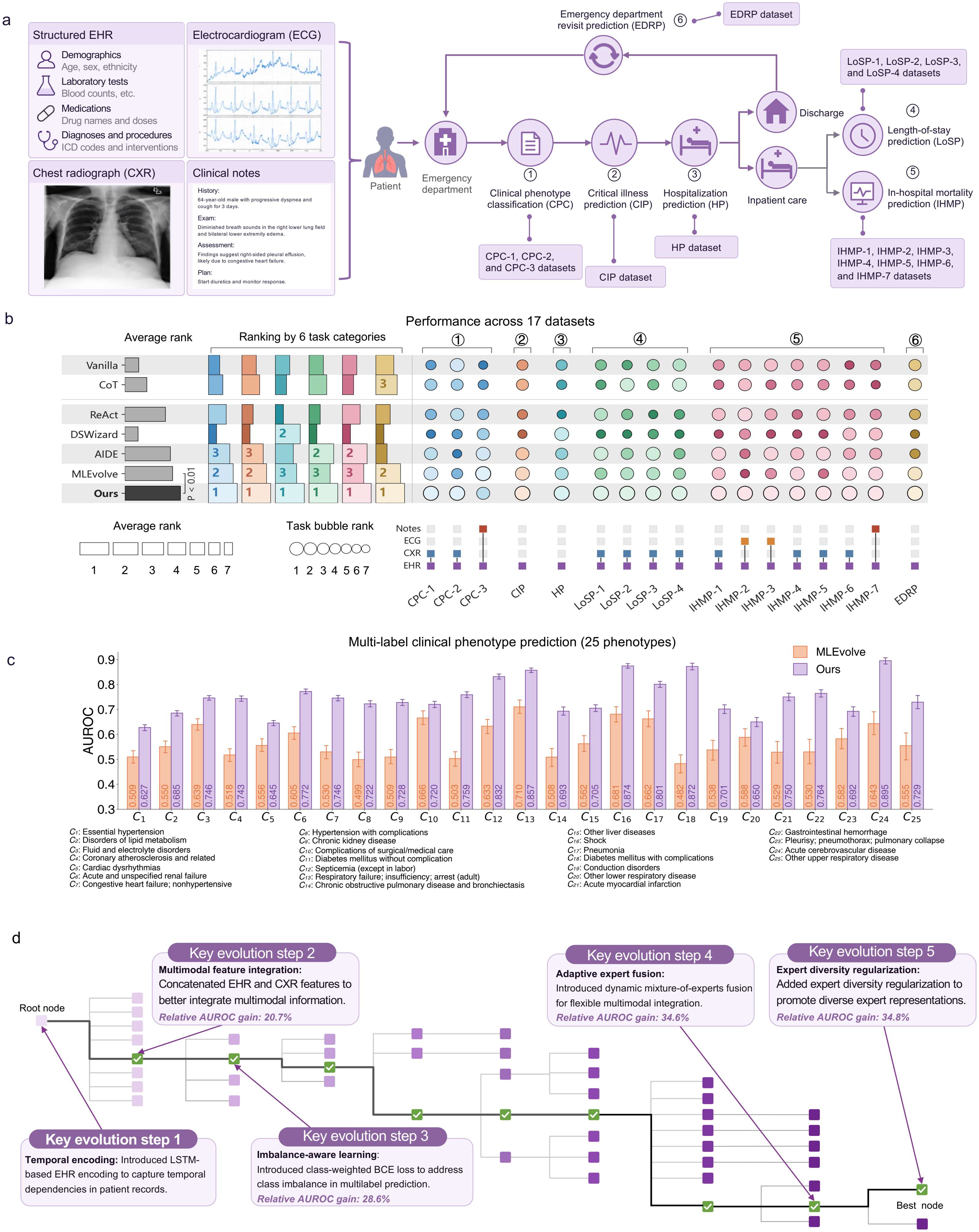

a
Structured EHR
Demographics
Age, sex, ethnicity
Laboratory tests
Blood counts, etc.
Medications
Drug names and doses
Diagnoses and procedures
ICD codes and interventions
Electrocardiogram (ECG)
Chest radiograph (CXR)
Clinical notes
History:
64-year-old male with progressive dyspnea and cough for 3 days.
Exam:
Diminished breath sounds in the right lower lung field and bilateral lower extremity edema.
Assessment:
Findings suggest right-sided pleural effusion, likely due to congestive heart failure.
Plan:
Start diuretics and monitor response.
Patient
Emergency department
① Clinical phenotype classification (CPC)
CPC-1, CPC-2, and CPC-3 datasets
② Critical illness prediction (CIP)
CIP dataset
③ Hospitalization prediction (HP)
HP dataset
Discharge
Inpatient care
④ Length-of-stay prediction (LoSP)
LoSP-1, LoSP-2, LoSP-3, and LoSP-4 datasets
⑤ In-hospital mortality prediction (IHMP)
IHMP-1, IHMP-2, IHMP-3, IHMP-4, IHMP-5, IHMP-6, and IHMP-7 datasets
Emergency department revisit prediction (EDRP) ⑥
EDRP dataset
b
Performance across 17 datasets
Average rank
Ranking by 6 task categories
① ② ③ ④ ⑤ ⑥
Vanilla
CoT 3
ReAct
DSWizard 2
AIDE 3 3 2 2
MLEvolve 2 2 3 3 3 2
**Ours** 1 1 1 1 1 1
$P < 0.01$
Average rank
1 2 3 4 5 6 7
Task bubble rank
1 2 3 4 5 6 7
Notes
ECG
CXR
EHR
CPC-1 CPC-2 CPC-3 CIP HP LoSP-1 LoSP-2 LoSP-3 LoSP-4 IHMP-1 IHMP-2 IHMP-3 IHMP-4 IHMP-5 IHMP-6 IHMP-7 EDRP
c
Multi-label clinical phenotype prediction (25 phenotypes)
MLEvolve
Ours
AUROC
0.9
0.8
0.7
0.6
0.5
0.4
0.3
0.509 0.627 $C_1$
0.550 0.685 $C_2$
0.639 0.746 $C_3$
0.518 0.743 $C_4$
0.556 0.645 $C_5$
0.605 0.772 $C_6$
0.530 0.746 $C_7$
0.499 0.722 $C_8$
0.509 0.728 $C_9$
0.666 0.720 $C_{10}$
0.503 0.759 $C_{11}$
0.633 0.832 $C_{12}$
0.710 0.857 $C_{13}$
0.508 0.693 $C_{14}$
0.562 0.705 $C_{15}$
0.681 0.874 $C_{16}$
0.662 0.801 $C_{17}$
0.482 0.872 $C_{18}$
0.538 0.701 $C_{19}$
0.588 0.650 $C_{20}$
0.529 0.750 $C_{21}$
0.530 0.764 $C_{22}$
0.582 0.692 $C_{23}$
0.643 0.895 $C_{24}$
0.555 0.729 $C_{25}$
$C_1$: Essential hypertension
$C_2$: Disorders of lipid metabolism
$C_3$: Fluid and electrolyte disorders
$C_4$: Coronary atherosclerosis and related
$C_5$: Cardiac dysrhythmias
$C_6$: Acute and unspecified renal failure
$C_7$: Congestive heart failure; nonhypertensive
$C_8$: Hypertension with complications
$C_9$: Chronic kidney disease
$C_{10}$: Complications of surgical/medical care
$C_{11}$: Diabetes mellitus without complication
$C_{12}$: Septicemia (except in labor)
$C_{13}$: Respiratory failure; insufficiency; arrest (adult)
$C_{14}$: Chronic obstructive pulmonary disease and bronchiectasis
$C_{15}$: Other liver diseases
$C_{16}$: Shock
$C_{17}$: Pneumonia
$C_{18}$: Diabetes mellitus with complications
$C_{19}$: Conduction disorders
$C_{20}$: Other lower respiratory disease
$C_{21}$: Acute myocardial infarction
$C_{22}$: Gastrointestinal hemorrhage
$C_{23}$: Pleurisy; pneumothorax; pulmonary collapse
$C_{24}$: Acute cerebrovascular disease
$C_{25}$: Other upper respiratory disease
d
Root node
**Key evolution step 1**
**Temporal encoding:** Introduced LSTM-based EHR encoding to capture temporal dependencies in patient records.
Key evolution step 2
**Multimodal feature integration:**
Concatenated EHR and CXR features to better integrate multimodal information.
***Relative AUROC gain: 20.7%***
Key evolution step 3
**Imbalance-aware learning**:
Introduced class-weighted BCE loss to address class imbalance in multilabel prediction.
***Relative AUROC gain: 28.6%***
Key evolution step 4
**Adaptive expert fusion:**
Introduced dynamic mixture-of-experts fusion for flexible multimodal integration.
***Relative AUROC gain: 34.6%***
Key evolution step 5
**Expert diversity regularization:**
Added expert diversity regularization to promote diverse expert representations.
***Relative AUROC gain: 34.8%***
Best node

# Figure 3

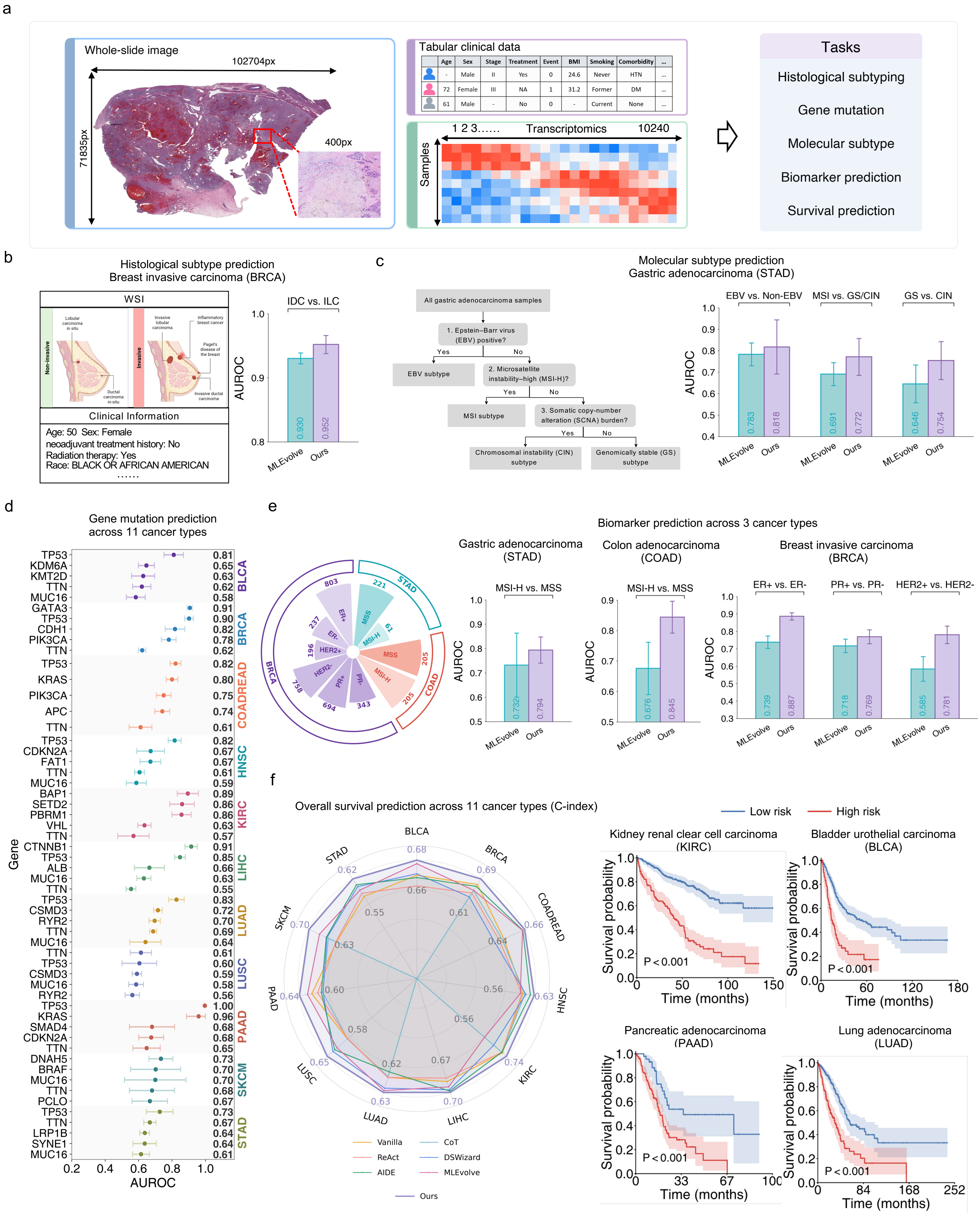

a
Whole-slide image
102704px
71835px
400px
Tabular clinical data

| | Age | Sex | Stage | Treatment | Event | BMI | Smoking | Comorbidity | ... |
|---|---|---|---|---|---|---|---|---|---|
| | - | Male | II | Yes | 0 | 24.6 | Never | HTN | ... |
| | 72 | Female | III | NA | 1 | 31.2 | Former | DM | ... |
| | 61 | Male | - | No | 0 | - | Current | None | ... |

1 2 3…… Transcriptomics 10240
Samples
Tasks
Histological subtyping
Gene mutation
Molecular subtype
Biomarker prediction
Survival prediction

b
Histological subtype prediction
Breast invasive carcinoma (BRCA)
WSI
Non-invasive
Lobular carcinoma in situ
Ductal carcinoma in-situ
Invasive
Invasive lobular carcinoma
Inflammatory breast cancer
Paget's disease of the breast
Invasive ductal carcinoma
Clinical Information
Age: 50 Sex: Female
neoadjuvant treatment history: No
Radiation therapy: Yes
Race: BLACK OR AFRICAN AMERICAN
……
IDC vs. ILC
AUROC
1.0
0.9
0.8
0.930
0.952
MLEvolve
Ours

c
Molecular subtype prediction
Gastric adenocarcinoma (STAD)
All gastric adenocarcinoma samples
1. Epstein–Barr virus (EBV) positive?
Yes
No
EBV subtype
2. Microsatellite instability–high (MSI-H)?
Yes
No
MSI subtype
3. Somatic copy-number alteration (SCNA) burden?
Yes
No
Chromosomal instability (CIN) subtype
Genomically stable (GS) subtype
AUROC
1.0
0.9
0.8
0.7
0.6
0.5
0.4
EBV vs. Non-EBV
0.783
0.818
MLEvolve
Ours
MSI vs. GS/CIN
0.691
0.772
MLEvolve
Ours
GS vs. CIN
0.646
0.754
MLEvolve
Ours

d
Gene mutation prediction
across 11 cancer types
Gene
BLCA
TP53 0.81
KDM6A 0.65
KMT2D 0.63
TTN 0.62
MUC16 0.58
BRCA
GATA3 0.91
TP53 0.90
CDH1 0.82
PIK3CA 0.78
TTN 0.62
COADREAD
TP53 0.82
KRAS 0.80
PIK3CA 0.75
APC 0.74
TTN 0.61
HNSC
TP53 0.82
CDKN2A 0.67
FAT1 0.67
TTN 0.61
MUC16 0.59
KIRC
BAP1 0.89
SETD2 0.86
PBRM1 0.86
VHL 0.63
TTN 0.57
LIHC
CTNNB1 0.91
TP53 0.85
ALB 0.66
MUC16 0.63
TTN 0.55
LUAD
TP53 0.83
CSMD3 0.72
RYR2 0.70
TTN 0.69
MUC16 0.64
LUSC
TTN 0.61
TP53 0.60
CSMD3 0.59
MUC16 0.58
RYR2 0.56
PAAD
TP53 1.00
KRAS 0.96
SMAD4 0.68
CDKN2A 0.68
TTN 0.65
SKCM
DNAH5 0.73
BRAF 0.70
MUC16 0.70
TTN 0.68
PCLO 0.67
STAD
TP53 0.73
TTN 0.67
LRP1B 0.64
SYNE1 0.64
MUC16 0.61
0.2 0.4 0.6 0.8 1.0
AUROC

e
Biomarker prediction across 3 cancer types
STAD
MSS 221
MSI-H 61
COAD
MSS 205
MSI-H 205
BRCA
PR- 343
PR+ 694
HER2- 758
HER2+ 196
ER- 237
ER+ 803
Gastric adenocarcinoma (STAD)
MSI-H vs. MSS
AUROC
1.0
0.9
0.8
0.7
0.6
0.5
0.732
0.794
MLEvolve
Ours
Colon adenocarcinoma (COAD)
MSI-H vs. MSS
AUROC
0.9
0.8
0.7
0.6
0.5
0.676
0.845
MLEvolve
Ours
Breast invasive carcinoma (BRCA)
AUROC
1.0
0.9
0.8
0.7
0.6
0.5
0.4
0.3
ER+ vs. ER-
0.739
0.887
MLEvolve
Ours
PR+ vs. PR-
0.718
0.769
MLEvolve
Ours
HER2+ vs. HER2-
0.585
0.781
MLEvolve
Ours

f
Overall survival prediction across 11 cancer types (C-index)
BLCA 0.68 0.66
BRCA 0.69 0.61
COADREAD 0.66 0.64
HNSC 0.63 0.56
KIRC 0.74 0.56
LIHC 0.70 0.67
LUAD 0.63 0.62
LUSC 0.65 0.58
PAAD 0.64 0.60
SKCM 0.70 0.63
STAD 0.62 0.55
Vanilla
ReAct
AIDE
CoT
DSWizard
MLEvolve
Ours
Low risk
High risk
Kidney renal clear cell carcinoma (KIRC)
Survival probability
1.0 0.8 0.6 0.4 0.2 0.0
P < 0.001
0 50 100 150
Time (months)
Bladder urothelial carcinoma (BLCA)
Survival probability
1.0 0.8 0.6 0.4 0.2 0.0
P < 0.001
0 60 120 180
Time (months)
Pancreatic adenocarcinoma (PAAD)
Survival probability
1.0 0.8 0.6 0.4 0.2 0.0
P < 0.001
0 33 67 100
Time (months)
Lung adenocarcinoma (LUAD)
Survival probability
1.0 0.8 0.6 0.4 0.2 0.0
P < 0.001
0 84 168 252
Time (months)

# Figure 4

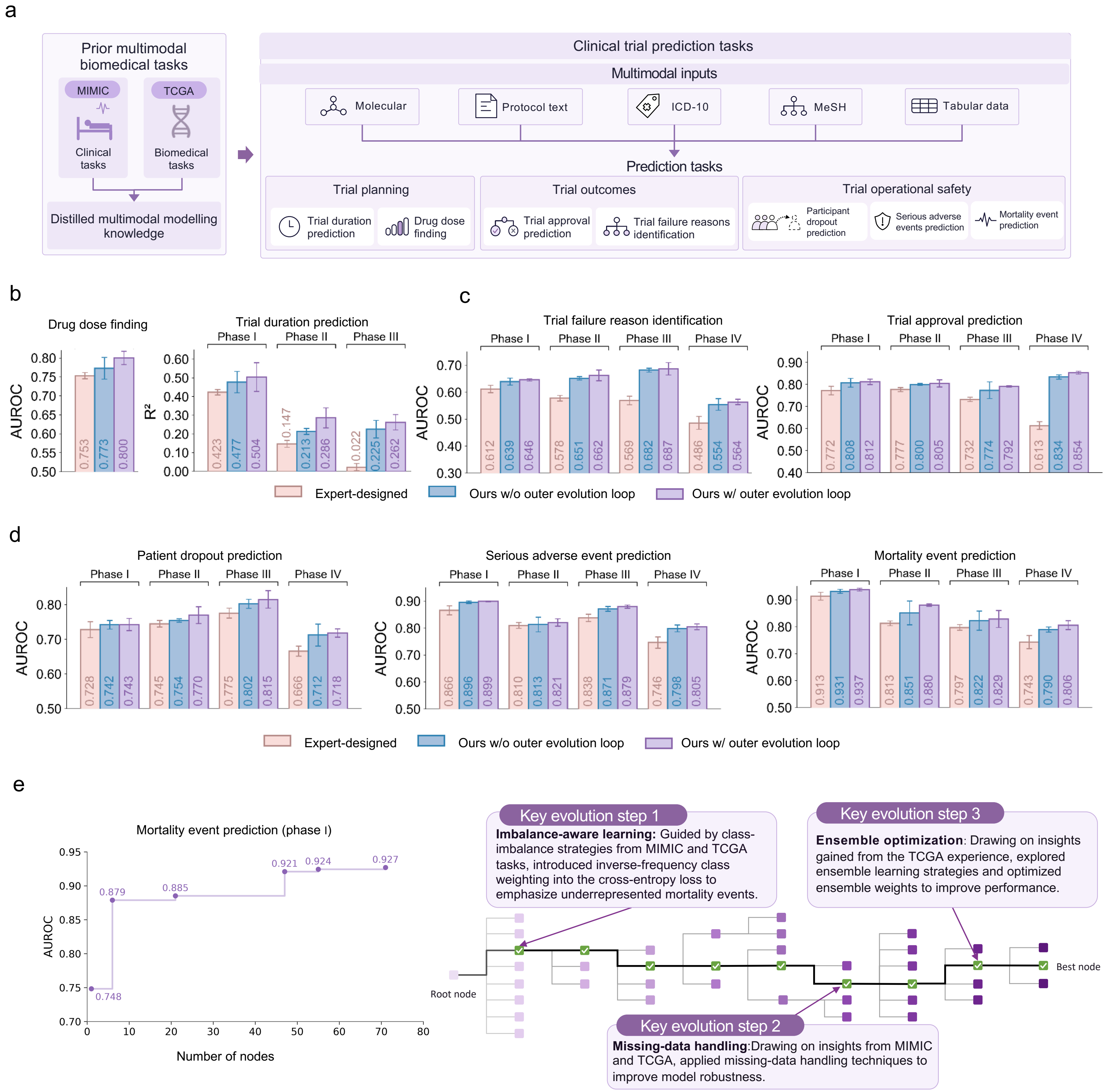

a
Prior multimodal biomedical tasks
MIMIC
Clinical tasks
TCGA
Biomedical tasks
Distilled multimodal modelling knowledge
Clinical trial prediction tasks
Multimodal inputs
Molecular
Protocol text
ICD-10
MeSH
Tabular data
Prediction tasks
Trial planning
Trial duration prediction
Drug dose finding
Trial outcomes
Trial approval prediction
Trial failure reasons identification
Trial operational safety
Participant dropout prediction
Serious adverse events prediction
Mortality event prediction
b
Drug dose finding
AUROC
0.80
0.75
0.70
0.65
0.60
0.55
0.50
0.753
0.773
0.800
Trial duration prediction
Phase I
Phase II
Phase III
$R^2$
0.60
0.50
0.40
0.30
0.20
0.10
0.00
0.423
0.477
0.504
0.147
0.213
0.286
0.022
0.225
0.262
c
Trial failure reason identification
Phase I
Phase II
Phase III
Phase IV
AUROC
0.70
0.60
0.50
0.40
0.30
0.612
0.639
0.646
0.578
0.651
0.662
0.569
0.682
0.687
0.486
0.554
0.564
Trial approval prediction
Phase I
Phase II
Phase III
Phase IV
AUROC
0.90
0.80
0.70
0.60
0.50
0.40
0.772
0.808
0.812
0.777
0.800
0.805
0.732
0.774
0.792
0.613
0.834
0.854
Expert-designed
Ours w/o outer evolution loop
Ours w/ outer evolution loop
d
Patient dropout prediction
Phase I
Phase II
Phase III
Phase IV
AUROC
0.80
0.70
0.60
0.50
0.728
0.742
0.743
0.745
0.754
0.770
0.775
0.802
0.815
0.666
0.712
0.718
Serious adverse event prediction
Phase I
Phase II
Phase III
Phase IV
AUROC
0.90
0.80
0.70
0.60
0.50
0.866
0.896
0.899
0.810
0.813
0.821
0.838
0.871
0.879
0.746
0.798
0.805
Mortality event prediction
Phase I
Phase II
Phase III
Phase IV
AUROC
0.90
0.80
0.70
0.60
0.50
0.913
0.931
0.937
0.813
0.851
0.880
0.797
0.822
0.829
0.743
0.790
0.806
Expert-designed
Ours w/o outer evolution loop
Ours w/ outer evolution loop
e
Mortality event prediction (phase I)
AUROC
0.95
0.90
0.85
0.80
0.75
0.70
0.748
0.879
0.885
0.921
0.924
0.927
0
10
20
30
40
50
60
70
80
Number of nodes
Key evolution step 1
**Imbalance-aware learning:** Guided by class-imbalance strategies from MIMIC and TCGA tasks, introduced inverse-frequency class weighting into the cross-entropy loss to emphasize underrepresented mortality events.
Key evolution step 3
**Ensemble optimization**: Drawing on insights gained from the TCGA experience, explored ensemble learning strategies and optimized ensemble weights to improve performance.
Root node
Best node
Key evolution step 2
**Missing-data handling**:Drawing on insights from MIMIC and TCGA, applied missing-data handling techniques to improve model robustness.

# Figure 5

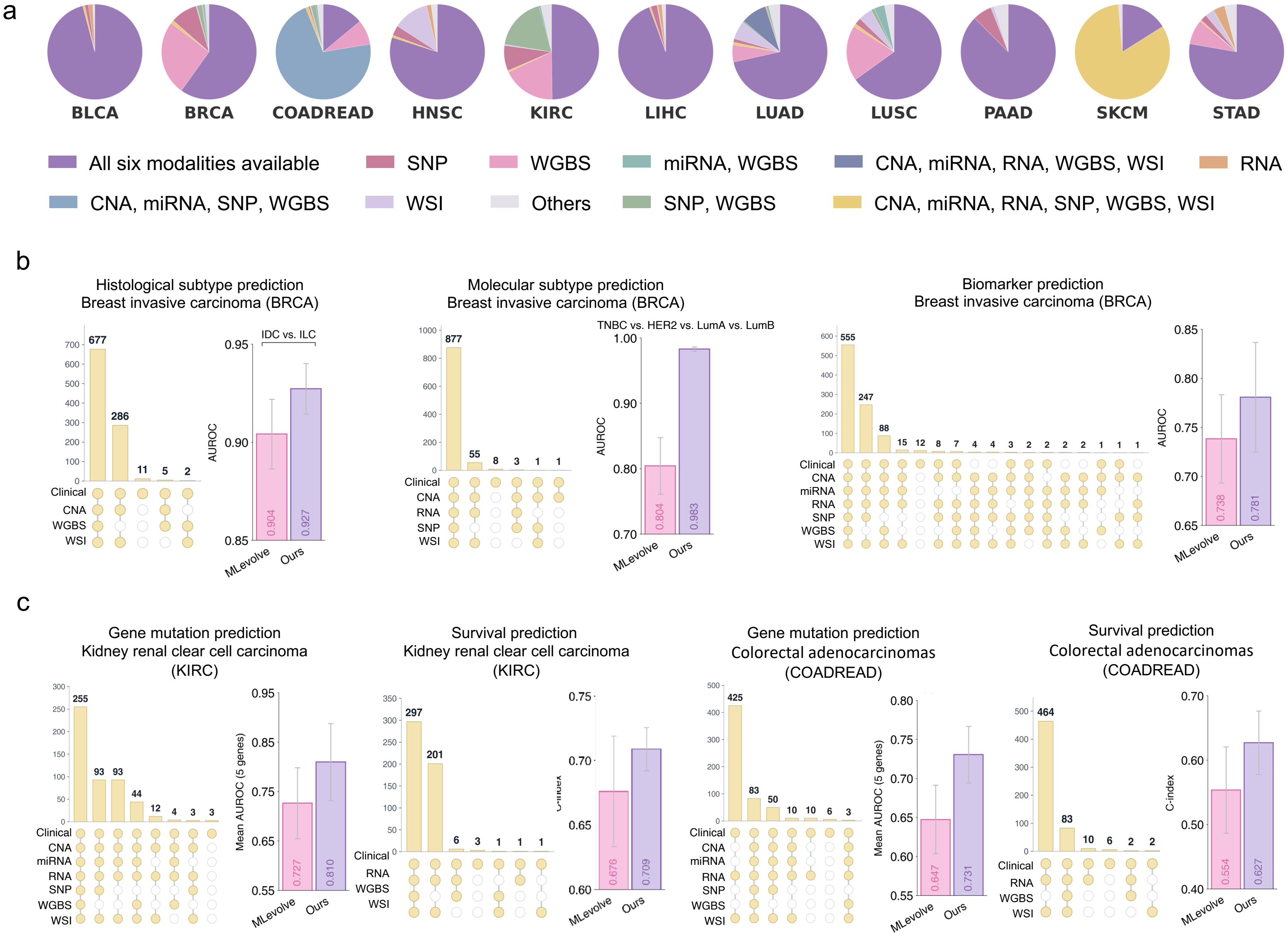

a
BLCA
BRCA
COADREAD
HNSC
KIRC
LIHC
LUAD
LUSC
PAAD
SKCM
STAD
All six modalities available
SNP
WGBS
miRNA, WGBS
CNA, miRNA, RNA, WGBS, WSI
RNA
CNA, miRNA, SNP, WGBS
WSI
Others
SNP, WGBS
CNA, miRNA, RNA, SNP, WGBS, WSI
b
Histological subtype prediction
Breast invasive carcinoma (BRCA)
700 600 500 400 300 200 100 0
677 286 11 5 2
Clinical
CNA
WGBS
WSI
IDC vs. ILC
AUROC
0.95 0.90 0.85
0.904 0.927
MLevolve
Ours
Molecular subtype prediction
Breast invasive carcinoma (BRCA)
1000 800 600 400 200 0
877 55 8 3 1 1
Clinical
CNA
RNA
SNP
WSI
TNBC vs. HER2 vs. LumA vs. LumB
AUROC
1.00 0.90 0.80 0.70
0.804 0.983
MLevolve
Ours
Biomarker prediction
Breast invasive carcinoma (BRCA)
600 500 400 300 200 100 0
555 247 88 15 12 8 7 4 4 3 2 2 2 2 1 1 1
Clinical
CNA
miRNA
RNA
SNP
WGBS
WSI
AUROC
0.85 0.80 0.75 0.70 0.65
0.738 0.781
MLevolve
Ours
c
Gene mutation prediction
Kidney renal clear cell carcinoma
(KIRC)
300 250 200 150 100 50 0
255 93 93 44 12 4 3 3
Clinical
CNA
miRNA
RNA
SNP
WGBS
WSI
Mean AUROC (5 genes)
0.95 0.85 0.75 0.65 0.55
0.727 0.810
MLevolve
Ours
Survival prediction
Kidney renal clear cell carcinoma
(KIRC)
350 300 250 200 150 100 50 0
297 201 6 3 1 1 1
Clinical
RNA
WGBS
WSI
C-index
0.75 0.70 0.65 0.60
0.676 0.709
MLevolve
Ours
Gene mutation prediction
Colorectal adenocarcinomas
(COADREAD)
500 400 300 200 100 0
425 83 50 10 10 6 3
Clinical
CNA
miRNA
RNA
SNP
WGBS
WSI
Mean AUROC (5 genes)
0.80 0.75 0.70 0.65 0.60 0.55
0.647 0.731
MLevolve
Ours
Survival prediction
Colorectal adenocarcinomas
(COADREAD)
500 400 300 200 100 0
464 83 10 6 2 2
Clinical
RNA
WGBS
WSI
C-index
0.70 0.60 0.50 0.40
0.554 0.627
MLevolve
Ours